# Topology Guided Design of Oxyfluoride Fast Ion Conductors from Oxide Frameworks

Jingchen Lian[a,b], Ruijuan Xiao[a,b*], Hong Li[a,c]

[a] Institute of Physics, Chinese Academy of Sciences, Beijing, 100190, China.

[b] School of Physical Sciences, University of Chinese Academy of Sciences, Beijing 100049, China

[c] Center of Materials Science and Optoelectronics Engineering, University of Chinese Academy of Sciences, Beijing 100049, China

*Corresponding author. Email: rjxiao@iphy.ac.cn

## ABSTRACT

Fast Li-ion transport in a stable host framework is essential for developing high-performance solid-state electrolytes. Pyrochlore lithium lanthanum niobium oxyfluorides have been synthesized as an electrolyte with high ionic conductivity and chemical stability. Inspired by this structure, we propose a topology-guided method for designing oxyfluoride fast ion conductors from oxide frameworks. The central idea is to combine a connected oxide framework that maintains structural stability with F-centered Li environments that facilitate ion migration. Oxides containing large alkali-metal cations often possess open channels or cavities, making them promising structural templates. By using the original alkali-metal sites as initial positions for F and introducing Li into the surrounding space, we construct oxyfluoride candidates with different framework topologies. Through machine-learning-potential-based screening and structural refinement, we identify two new candidates: hexagonal tungsten bronze (HTB) type $Li_4Nb_3O_9F$ and mixed octahedral–tetrahedral (Mixed O-T) type $Li_3Nb_2SiO_8F$. A fine-tuned NequIP model predicts room temperature ionic conductivities of 13.46 and 1.66 mS/cm for $Li_4Nb_3O_9F$ and $Li_3Nb_2SiO_8F$, respectively. Further analysis reveals that Li ions migrate between neighboring sites through changes in the coordination around F, similar to that in pyrochlores. These results suggest that combining a connected oxide framework with F-centered Li coordination environments is a design route to fast ion conductors beyond pyrochlores.

## 1. Introduction

Solid state electrolytes (SSEs) are important for the development of safer, high energy density lithium batteries. Among inorganic SSEs, sulfides and halides often provide high ionic conductivity and good processability, whereas oxides are generally more chemically robust but can suffer from limited Li mobility[1]. Finding oxide-based conductors that combine framework stability with rapid Li transport therefore remains an important challenge.

Anion chemistry offers a route to this goal beyond conventional cation substitution. The topology and connectivity of the anion framework determine the available Li migration pathways and bottlenecks, and corner-sharing oxide frameworks have been identified as promising hosts for fast Li transport[2,3]. Mixed-anion compounds provide further flexibility because different anions can occupy distinct sites and create different local environments[4]. Several mechanisms illustrate how anion chemistry can improve Li mobility. In sulfide–halide argyrodites $Li_6PS_5X$ (X = Cl, Br, I), anion disorder changes the Li-site distribution and promotes transport between neighboring Li cages[5,6]. More generally, fast ion conductors can exhibit a frustrated energy landscape in which Li occupies several distorted sites with similar energies, as demonstrated for $LiTi_2(PS_4)_3$[7]. Yang et al. further showed[8] that anions not bonded to the immobile framework cations can also create smooth energy landscapes. The long-range transport becomes possible if the low-energy regions connect together. Another example is the oxychloride $LiNbOCl_4$, where framework flexibility and correlated disorder support high conductivity[9,10]. These findings show how anion disorder, local coordination and pathway connectivity can influence ionic conductivity.

Oxyfluorides provide an opportunity to assign different structural roles to O and F. A representative example is the pyrochlore family $Li_{2-x}La_{(1+x)/3}M_2O_6F$ (M = Nb, Ta). Aimi et al. reported[11] a room temperature bulk conductivity of 7.0 mS/cm for $Li_{1.25}La_{0.58}Nb_2O_6F$ and described a “monkey-bar” mechanism in which Li migrates between metastable positions while changing its coordination to nearby F anions. NMR measurements later confirmed rapid Li diffusion and linked this behavior to local disorder around F[12]. More recently, spark plasma sintering yielded dense pellets with a reported bulk conductivity of 15 mS/cm at 300 K[13], while millimeter-sized single crystals reached 16.3 mS/cm[14] at 25℃. In the pyrochlore structure, the Nb–O octahedra form a connected framework, whereas F occupies open regions containing Li, La, and vacancies. The F-centered coordination environment provides multiple metastable Li positions and promotes fast Li-ion transport. This prototype inspires us a design strategy: a connected oxide framework and F-centered Li environments within its channels or cavities. To translate this design strategy into new materials, we developed a physics-informed generator that constructs oxyfluoride structures from oxide templates. The generator starts with oxides containing large alkali-metal cations (K, Rb, or Cs), which often occupy open channels or cavities. These cations are removed, then Li and F are introduced around the alkali-metal sites according to the target composition and charge neutrality. Their initial arrangements are optimized using geometric constraints. This approach generates chemically reasonable oxyfluoride candidates for subsequent structural relaxation and energetic screening.

Here, we extend this structure feature beyond the pyrochlore structure using a topology-guided and template-based workflow (Fig. 1). We first seek oxide frameworks with suitable channels or cavities occupied by large alkali cations. These sites serve as initial positions for F, while Li sites are generated nearby under geometric and symmetry constraints. Candidate oxyfluorides are then refined and screened using the pretrained NequIP-OAM-L[15,16] machine-learning interatomic potential (MLIP). The energy above the convex hull ($E_{hull}$) cutoff of 50 meV/atom[17] and short molecular dynamics simulations[18] are used to identify promising structures. We use the known pyrochlore $Li_9La_5Nb_{16}O_{48}F_8$ (LLNOF) as a reference and identify two new candidates from different framework families: hexagonal tungsten bronze (HTB) type $Li_4Nb_3O_9F$ and mixed octahedral–tetrahedral (Mixed O-T) type $Li_3Nb_2SiO_8F$. After fine-tuning the interatomic potential, we evaluate their stability, Li-ion conductivity, and F-associated migration behavior. The predicted room temperature conductivities of $Li_4Nb_3O_9F$ and $Li_3Nb_2SiO_8F$ are 13.46 and 1.66 mS/cm, respectively. These results show that F-centered Li transport can be retained across distinct oxide framework topologies and provide a practical route to exploring oxyfluoride conductors beyond pyrochlores.

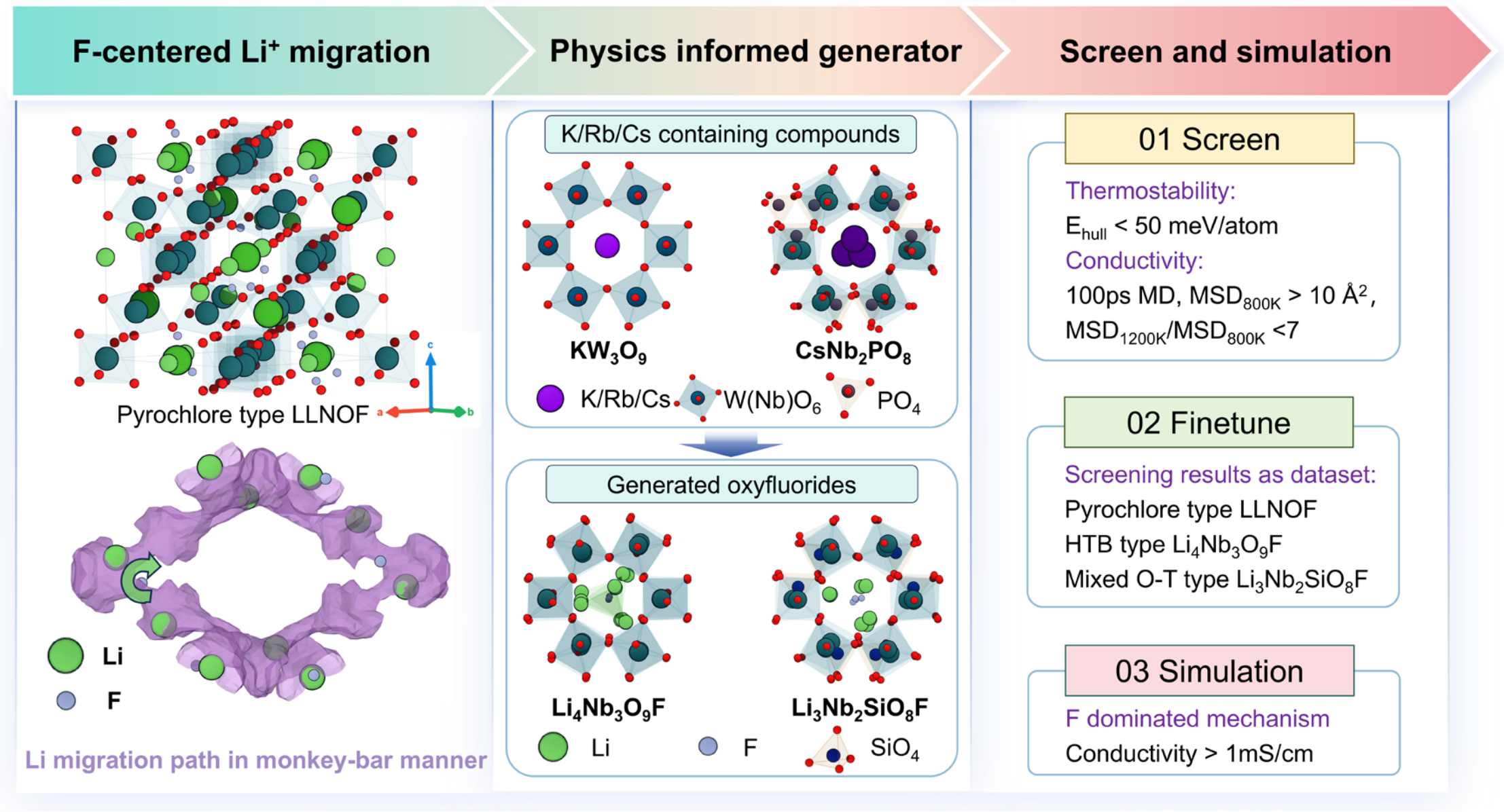

Fig. 1 Overview of the topology-guided oxyfluoride design strategy, from the F-centered migration motif in LLNOF to oxide-template generation, structure screening, and transport analysis.

## 2. Results and Discussion

## 2.1 Physics informed generation of oxyfluoride structures

To construct oxyfluoride candidates while retaining the characteristic topology of oxide hosts, we developed a physics informed and template-based structure generation strategy. Oxides containing large alkali cations such as K, Rb, or Cs were used as parent templates because these cations often occupy open channels or cavities within relatively rigid oxide frameworks. Framework cations were substituted when needed to satisfy the target composition while preserving the original oxygen coordination polyhedron. The large alkali cations were then removed, and their original sites were used for the initial placement of F anions. Li candidate sites around each F center were generated by periodic Voronoi analysis and filtered using Li-F, Li-O, Li-M (framework cation), and Li-Li distances. Symmetry operations were used to generate equivalent Li sites around F centers when applicable. The Li content was fixed by the target composition, ensuring the same stoichiometry and charge balance for all candidates. A simulated-annealing search was then used to select favorable combinations of Li sites. The resulting structures were fully relaxed with the NequIP-OAM-L[15,16] MLIP, and the relaxed energies were used for ranking.

Because the template generation step still imposes priors on the initial F positions and Li-F arrangements, static relaxation may cause the structures in a local minimum close to the initial configurations. We therefore added an MD based configurational refinement step. The candidates from relaxation were simulated for 100 ps at 1000 K, and snapshots were extracted every 1 ps. Each snapshot was then quenched by zero-temperature structural relaxation, which maps the sampled configurations onto nearby local minimum of the potential energy surface. The quenched structure with lowest energy was retained for subsequent density functional theory (DFT) calculations and detailed Li transport analysis. Thus, the template generator provides physically reasonable starting structures, while high temperature sampling allows Li and F to reorganize beyond the initial local motif.

## 2.2 Screening of oxide frameworks and fine-tuning of the NequIP model

### 2.2.1 Retrieval and classification of oxide templates

Oxide structures containing at least one large alkali cation (K, Rb, or Cs) were retrieved from the Materials Project[19] and analyzed as potential framework templates. The large alkali species were treated as removable cations, whereas the remaining non alkali cations and O atoms were used to describe the oxide framework. Local coordination environments were identified using the CrystalNN method[20,21]. Framework cations with coordination numbers of four, five, and six were classified as tetrahedral, penta-coordinated, and octahedral centers, respectively. Polyhedral connectivity was further described by the number of shared O atoms between neighboring framework cations, corresponding to corner-, edge-, and face-sharing connections.

Templates were grouped using the relative fractions of tetrahedral and octahedral units, their connections, channel geometry, composition, and symmetry. We focused on three framework families: pyrochlore, hexagonal tungsten bronze (HTB)-like, and mixed octahedral-tetrahedral (Mixed O-T) frameworks. These labels describe similarity in the selected structural descriptors rather than rigorous crystallographic prototype assignments. Representative oxide templates from the three families are listed in Tables S1-S3.

The selected oxide templates were converted into oxyfluoride candidates using the workflow described above and were first screened in thermodynamic stability and Li diffusion properties with NequIP-OAM-L[15,16]. As shown in Fig. 2, structures with $E_{hull}$ below 50 meV/atom were retained as potentially accessible metastable candidates, since experimentally accessible metastability is known to depend strongly on chemistry[17,22]. Li mobility was then evaluated by short MD simulations using the screening idea of Zhu et al[18]. A candidate was required to show a Li mean-square displacement (MSD) above 10 $Å^2$ after 100 ps at 800 K. In addition, $MSD_{1200K}/MSD_{800K}$ was required to be below 7. The first criterion removes structures with negligible Li migration, while the second provides an empirical measure of weak temperature dependence and helps exclude candidates with a large activation barrier.

This screening identified representative fast ion conductors from all three framework families. The pyrochlore family is represented by LLNOF ($Li_9La_5Nb_{16}O_{48}F_8$), which serves as the experimentally established reference. Two new candidates were selected from the other families: HTB-type $Li_4Nb_3O_9F$ and Mixed O-T-type $Li_3Nb_2SiO_8F$. The crystallographic information files (CIFs) of representative structures are shown in the Supporting Information. Finding fast Li transport in three distinct framework topologies suggests that combining an open oxide framework with F-centered Li environments is not restricted to the pyrochlore lattice.

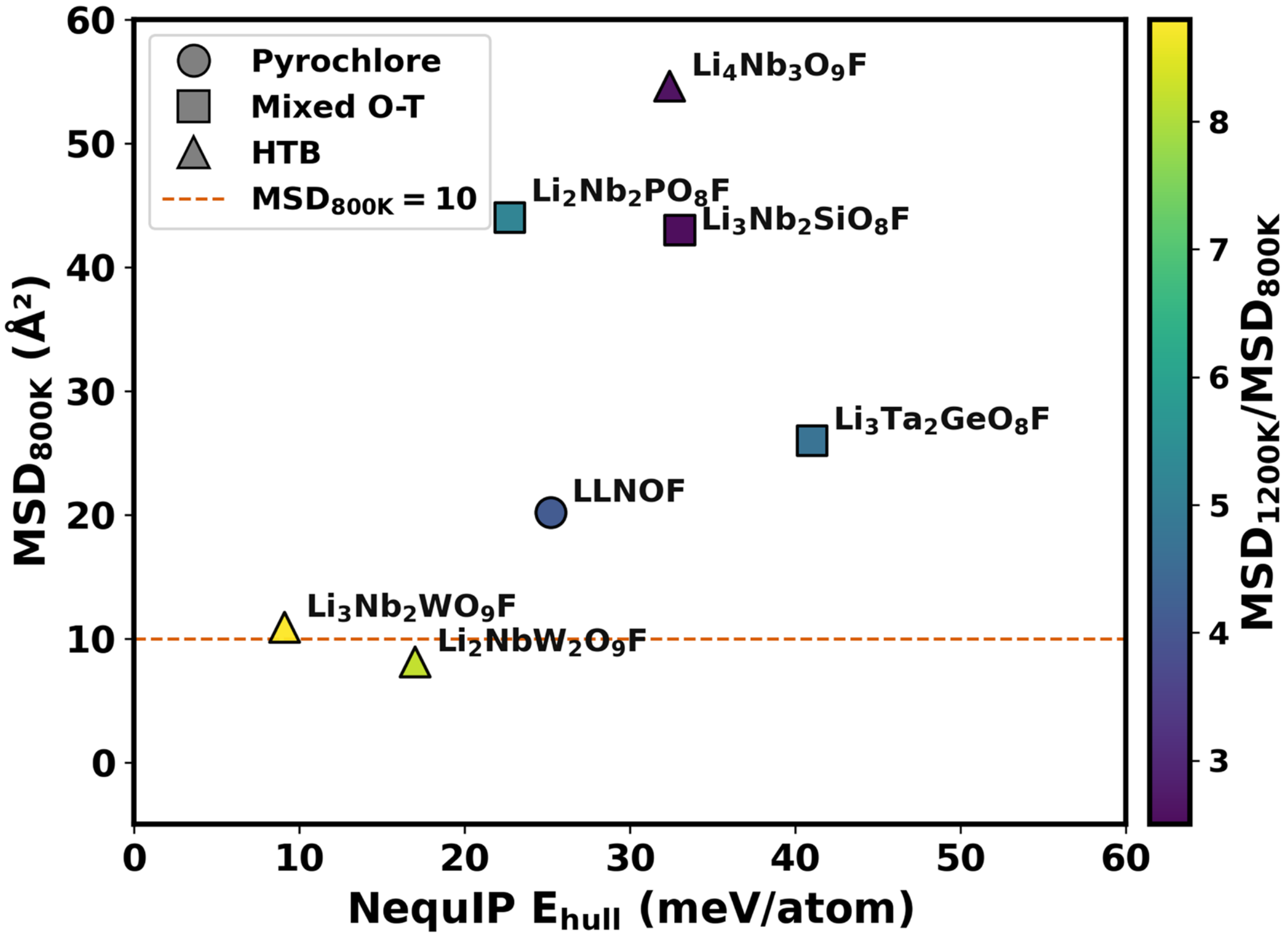

Fig. 2 Screening of thermodynamic stability and Li diffusion for the generated oxyfluoride candidates. The color scale denotes $MSD_{1200K}/MSD_{800K}$. The initial structures are relaxed by NequIP-OAM-L at 0K.

### 2.2.2 Energetic preference of O/F distributions

The structure generation strategy assumes that F preferentially occupies channel or cavity environments associated with mobile Li rather than becoming part of the strongly bonded Nb-O framework. Because anion ordering can strongly affect the energetics and local coordination of mixed anion compounds[23,24], we sampled alternative O/F distributions for LLNOF, $Li_4Nb_3O_9F$, and $Li_3Nb_2SiO_8F$ while keeping the overall composition fixed to test our assumption.

Two sampling strategies were used. In the symmetry guided approach, O and F sites were first treated as chemically equivalent for symmetry analysis, and F atoms were assigned to complete symmetry related groups of anion sites. Symmetry equivalent configurations were removed, and representative structures were selected by considering retained symmetry. In parallel, random O/F configurations were generated by uniformly sampling anion sites at fixed F content without symmetry constraints. For each material and each strategy, 200 configurations were generated and relaxed, and their relative stabilities were evaluated from $E_{hull}$ values estimated with NequIP-OAM-L. The structures obtained from the template generation workflow are highlighted by red circles in Fig. S1. In all three framework types, the lowest energy region corresponds to configurations in which F occupies Li-rich channel environments and coordinates mainly with Li-site species (Li and, for LLNOF, La), rather than directly entering the Nb coordination shell. Configurations containing direct Nb-F coordination are generally higher in energy. This result supports the main structural assumption of the design strategy: the Nb-O framework is energetically favored to remain intact, while F is stabilized in the channel region where it can form a distinct local environment for mobile Li.

### 2.2.3 Fine-tuning and validation of the NequIP model

The pretrained NequIP-OAM-L[15,16] model is suitable for broad screening, but quantitative Li-transport simulations require higher accuracy for the target oxyfluoride chemical space, especially for the forces on mobile Li. We therefore fine-tuned the pretrained model using first-principles data from LLNOF, $Li_4Nb_3O_9F$, and $Li_3Nb_2SiO_8F$. For each structure, 600 configurations were collected from NVT MD simulations at 800, 1000, and 1200 K. To improve the description of lattice deformation and thermal expansion, an additional 120 configurations per material were obtained from NPT simulations at 300, 800, 1000, and 1200 K, with 30 configurations at each temperature. The cell strain of each frame was calculated relative to the 0K-relaxed cell, and configurations with larger deformations and greater differences from previously selected frames were given higher priority. All selected configurations were evaluated by static DFT calculations, yielding a dataset of 2160 configurations across the three materials. The dataset was divided into training, validation, and test sets in an 8:1:1 ratio. In addition, an independent test dataset containing 900 configurations was prepared, comprising 100 NVT and 200 NPT configurations for each material. These independent configurations were excluded from model training and validation and were used to evaluate the accuracy of the fine-tuned model.

We first examined the fine-tuning performance within individual compounds. Three separate models were fine-tuned using data from LLNOF, $Li_4Nb_3O_9F$, and $Li_3Nb_2SiO_8F$, respectively, and then evaluated on their corresponding independent test trajectory (Fig. S2). Despite the relatively small training sets, these structure specific models achieved energy RMSEs of about 0.6 meV/atom and force RMSEs of about 18 meV/Å. However, good accuracy within a single compound does not necessarily indicate that the model can be applied to other compositions.

To evaluate cross-composition transferability, we further tested each individually fine-tuned model on the combined independent test set containing all three compounds (Fig. S3). when a model trained on one compound was tested against the full independent dataset, it showed clear energy offsets and larger force errors for chemical environments absent from its training set. Thus, fine-tuning improves accuracy within the target domain but should not be assumed to preserve the broad transferability of the pretrained model. In our workflow, the broadly applicable pretrained model was therefore used for the initial screening of diverse candidates, whereas the fine-tuned model was applied only after promising compositions have been selected.

The final model was fine-tuned using the combined dataset of LLNOF, $Li_4Nb_3O_9F$ and $Li_3Nb_2SiO_8F$ and converged after 148 epochs. On the held-out test set from the fine-tuning dataset, the RMSEs of energy, force, and stress were 0.262 meV/atom, 17.3 meV/Å, and 0.134 meV/$Å^3$, respectively (Fig. S4). We then compared the pretrained and fine-tuned models on the independent 900-frame test set containing all three structures (Fig. S5). Fine-tuning reduced the energy RMSE from 3.6 to 0.5 meV/atom and the force RMSE from 57.1 to 17.2 meV/Å. The force error decreased for every element, with the Li force RMSE dropping from 58.0 to 16.7 meV/Å. This improvement is particularly important because the accuracy of Li forces directly affects the migration trajectories and diffusion coefficients obtained from MD simulations. The jointly fine-tuned model was therefore used for all subsequent Li-ion transport and migration mechanism analyses.

## 2.3 First-principles stability and electronic properties

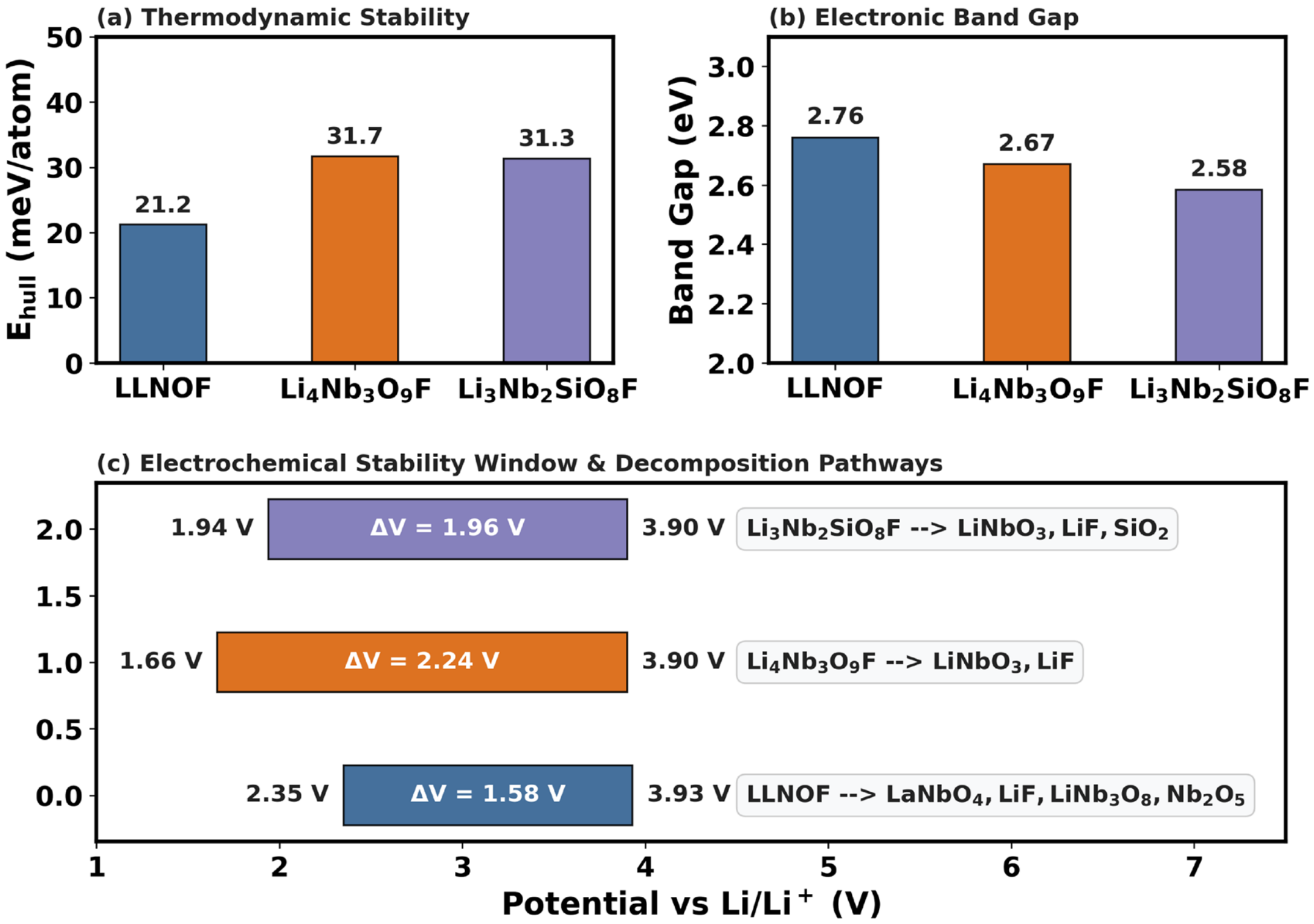

Fig. 3 DFT calculated (a) $E_{hull}$, (b) electronic band gaps, and (c) electrochemical stability windows and decomposition products of LLNOF, $Li_4Nb_3O_9F$, and $Li_3Nb_2SiO_8F$.

The three representative structures were optimized by DFT, and their thermodynamic and electronic properties were evaluated (Fig. 3). The calculated $E_{hull}$ values are 21.2 meV/atom for LLNOF, 31.7 meV/atom for $Li_4Nb_3O_9F$, and 31.3 meV/atom for $Li_3Nb_2SiO_8F$. The two new compounds therefore lie in a metastability range close to that of the experimentally accessible LLNOF reference. Their band gaps are also similar: 2.76 eV for LLNOF, 2.67 eV for $Li_4Nb_3O_9F$, and 2.58 eV for $Li_3Nb_2SiO_8F$. The calculated electrochemical stability windows extend from 2.35 to 3.93 V for LLNOF, 1.66 to 3.90 V for $Li_4Nb_3O_9F$, and 1.94 to 3.90 V for $Li_3Nb_2SiO_8F$, corresponding to window widths of 1.58, 2.24, and 1.96 V, respectively.

## 2.4 Li-ion transport and F-centered migration mechanism

In previous work on LLNOF, Li migrates through sequential F-associated metastable sites and follows a characteristic monkey-bar like path around F[11,25]. To test whether this local migration feature can be transferred to other oxide frameworks, long timescale MD simulations with the fine-tuned model were performed at 300K for the LLNOF, $Li_4Nb_3O_9F$, and $Li_3Nb_2SiO_8F$ structures. Fig. 4 compares their frameworks and Li trajectories. In pyrochlore LLNOF, large six-membered rings formed by six $NbO_6$ octahedra are visible along both the [110] and [−110] directions. The Li/La sublattice and F anions occupy the open regions inside these rings. $Li_4Nb_3O_9F$ contains a large-ring motif but has an HTB-like topology. Its $NbO_6$ six-membered channels extend mainly along the a axis, with F close to the channel center and coordinated by about four Li ions on average, forming an $FLi_4$-like local environment (Fig. S6). Although the framework appears to favor one-dimensional transport, the 300 K trajectories show both migration along the a-axis tunnel and transverse hops into triangular interstitial regions between neighboring $NbO_6$ octahedra. These transverse events connect adjacent tunnels and produce a three-dimensionally connected. $Li_3Nb_2SiO_8F$ provides a third topology in which $NbO_6$ octahedra and $SiO_4$ tetrahedra jointly form the framework. Viewed along the c axis, it shows a pseudo-hexagonal large channel with Li diffusion both within and between neighboring channels. This apparent channel is generated by three similar $NbO_6$-$SiO_4$ polyhedral layers that are laterally shifted relative to one another, rather than by a single coplanar ring. The shifted stacking creates a more tortuous three-dimensional pathway (Fig. S7).

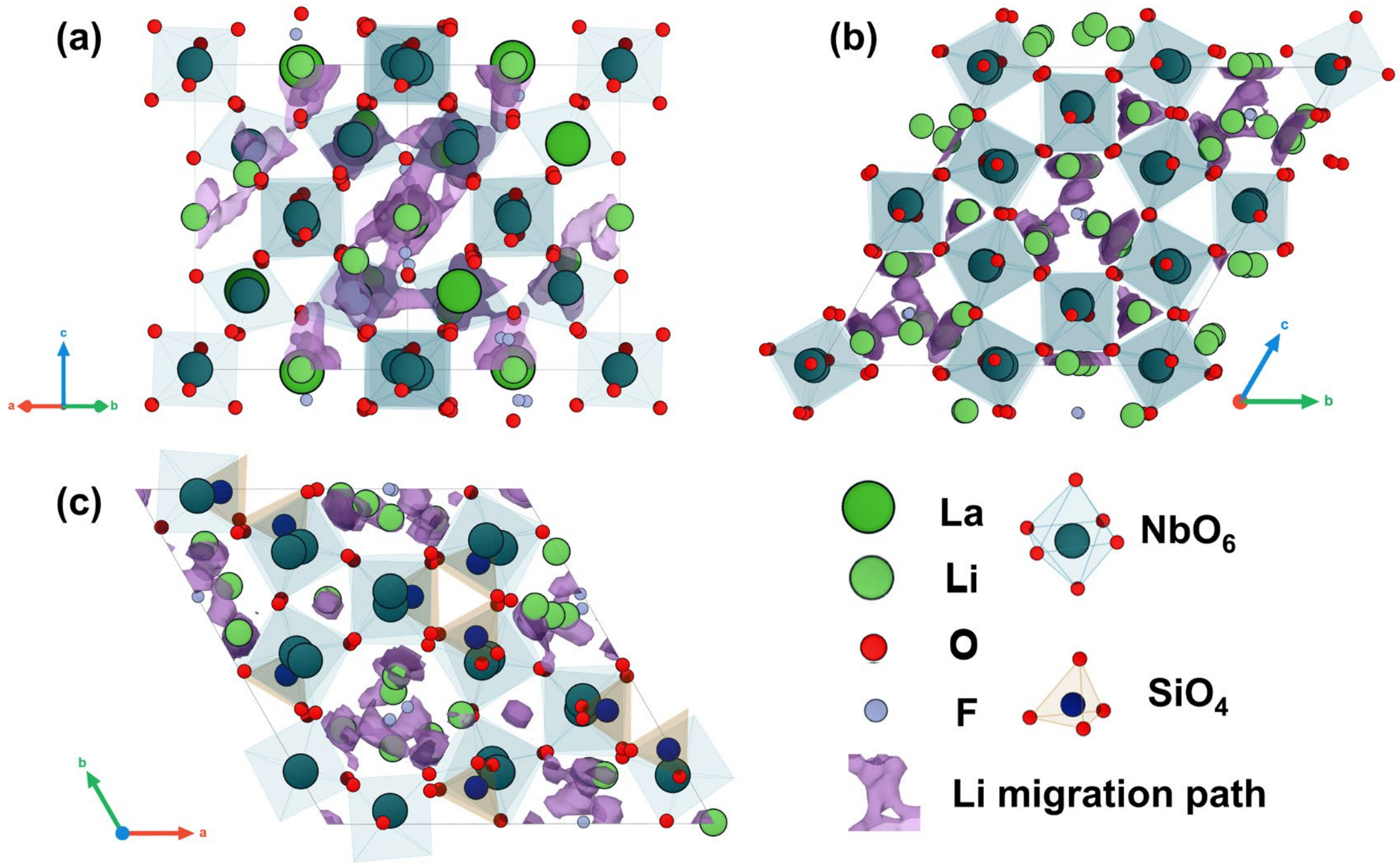

Fig. 4 Representative structures and accumulated $Li^+$ migration trajectories at 300K by fine-tuned model for (a) LLNOF, (b) $Li_4Nb_3O_9F$, and (c) $Li_3Nb_2SiO_8F$. The purple Li migration path encompasses 98% of the Li sites.

Transport properties were first estimated from multi temperature MD simulations. For each material, three independent 200 ps trajectories with different initial velocities were generated at each temperature between 800 and 1200 K. Li diffusion coefficients were obtained from the MSD and fitted to the Arrhenius relation. The resulting activation energies are 0.15 eV for LLNOF, 0.19 eV for $Li_4Nb_3O_9F$, and 0.24 eV for $Li_3Nb_2SiO_8F$ (Fig. 5). Arrhenius extrapolation gives 300 K ionic conductivities of 12.99, 15.96, and 1.39 mS/cm, respectively. The calculated LLNOF activation energy is close to the 0.14 eV high-temperature experimental value reported by Kuwata et al[26]. A more recent study reported a room-temperature bulk conductivity of 15 mS/cm for spark-plasma-sintered $Li_{1.25}La_{0.58}Nb_2O_6F$[13] and 16.3 mS/cm for $Li_{1.39}La_{0.54}Nb_2O_6F$ single crystal[14]. Because extrapolation from short high temperature trajectories can introduce substantial uncertainty in room temperature conductivity, especially if the transport mechanism changes with temperature[27], we also performed direct long time simulations at 300 K. Three independent 3 ns trajectories were generated for each compound. The MSDs were averaged over the three replicas, and the central 20-80% interval was used for linear fitting to reduce the influence statistical fluctuations. The direct 300 K simulations give ionic conductivities of 15.25 mS/cm for LLNOF, 13.46 mS/cm for $Li_4Nb_3O_9F$, and 1.66 mS/cm for $Li_3Nb_2SiO_8F$ (Fig. 5). Both approaches identify the two new compounds as fast Li-ion conductors with room temperature conductivities in the mS/cm range.

Direction-resolved MSDs are shown in Fig. S8. All three compounds show some transport anisotropy. Even LLNOF, which has an intrinsically three-dimensional pyrochlore network, exhibits different MSDs along different directions because the Li/La arrangement breaks the statistical equivalence of the ideal pathways. The anisotropy is also appeared $Li_4Nb_3O_9F$ and $Li_3Nb_2SiO_8F$. However, the MSD components perpendicular to the tunnel directions remain non negligible for both $Li_4Nb_3O_9F$ and $Li_3Nb_2SiO_8F$. This is consistent with the inter channel hops in the trajectory maps and supports their description as three dimensionally connected.

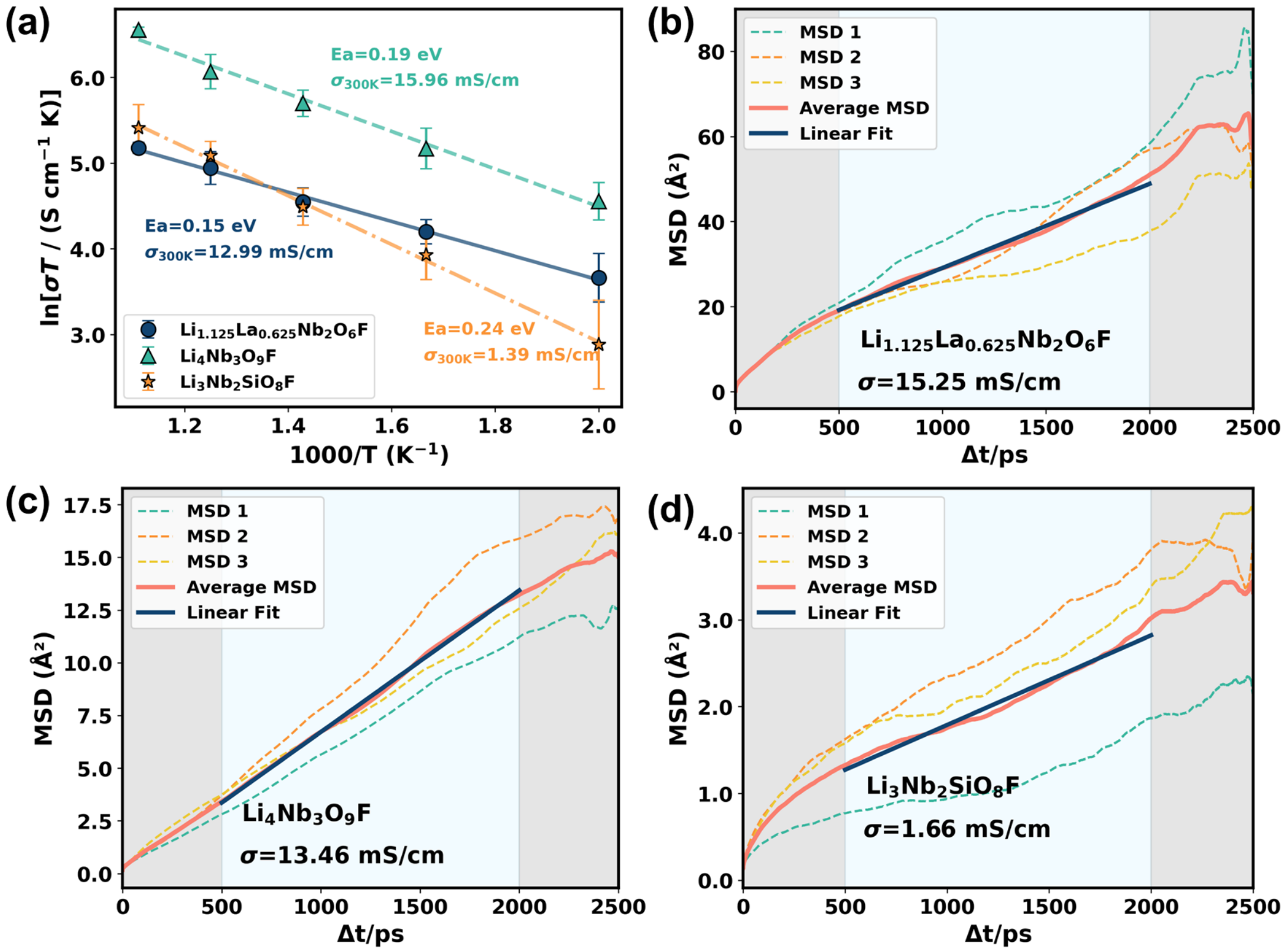

Fig. 5 (a) Arrhenius plot of $Li^+$ conductivity for LLNOF ($Li_{1.125}La_{0.625}Nb_2O_6F$), $Li_4Nb_3O_9F$ and $Li_3Nb_2SiO_8F$ obtained with the fine-tuned model. (b-d) Li MSD profiles from the 300 K, 3 ns simulations of LLNOF, $Li_4Nb_3O_9F$ and $Li_3Nb_2SiO_8F$, respectively.

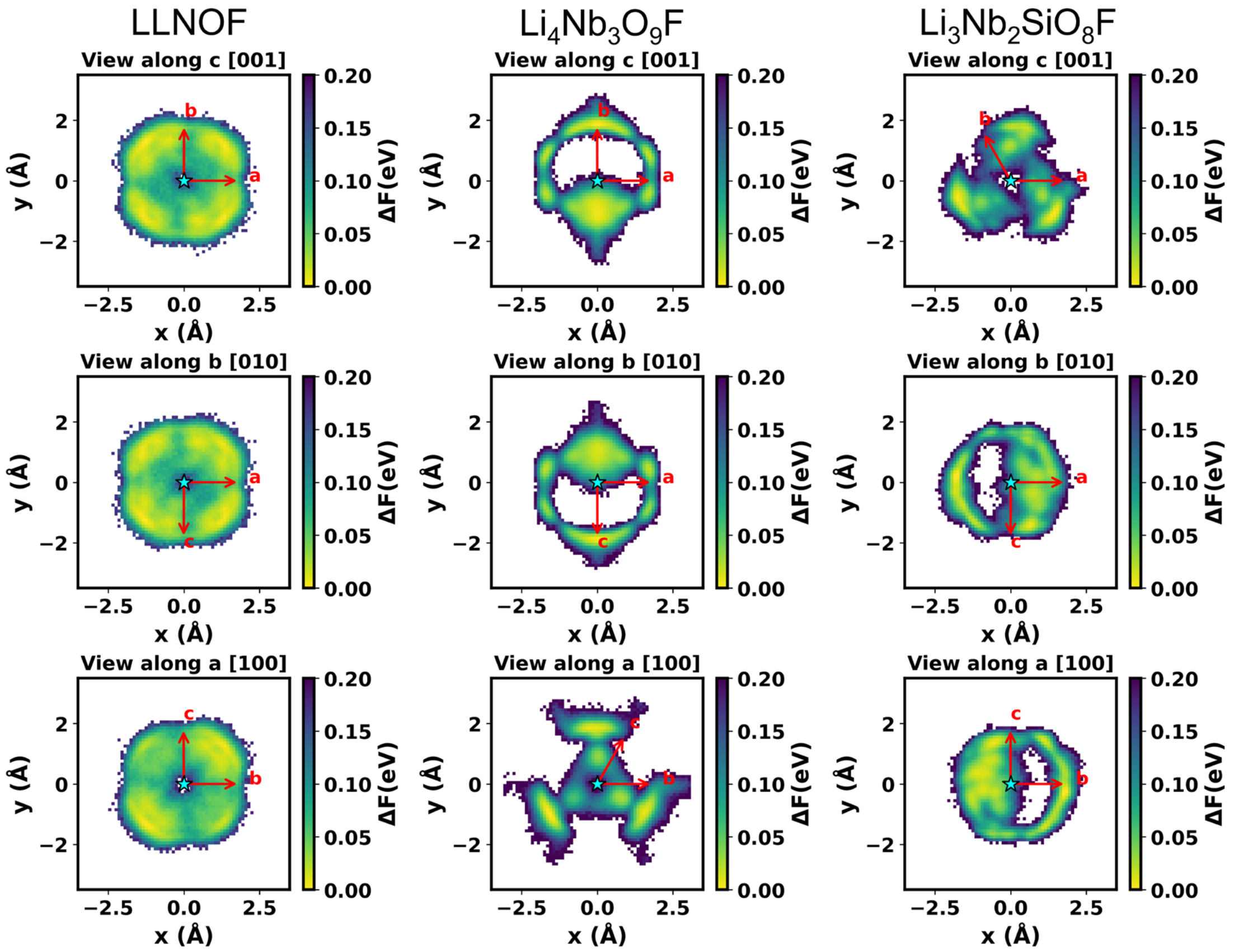

Fig. 6 F-centered Li potential of mean force (PMF) maps for LLNOF (left), $Li_4Nb_3O_9F$ (middle), and $Li_3Nb_2SiO_8F$ (right), obtained from 300 K MD trajectories. The top, middle, and bottom rows show the Cartesian xy, xz, and yz projections, respectively. Cyan stars mark the average positions of all F sites.

To determine whether the three frameworks share a common local transport landscape, we constructed F-centered Li probability distributions from the 300 K, 3 ns trajectories. For each MD frame, every F atom was used as a local origin and the relative positions of nearby Li ions were accumulated. The Li-F radial distribution functions and corresponding PMFs are shown in Fig. S9. The first Li-F coordination shell radii are 2.93 Å for LLNOF, 3.07 Å for $Li_4Nb_3O_9F$, and 2.61 Å for $Li_3Nb_2SiO_8F$. In all three systems, the radial Li-F PMF barrier is higher than the corresponding Li-O barrier, indicating that radial motion away from the F coordination environment is less favorable. This provides a simple energetic reason for Li to move around F while partly maintaining its Li-F coordination.

The three-dimensional F-centered Li probability distributions were further projected onto the Cartesian xy, xz, and yz planes and converted to relative free-energy maps (Fig. 6). LLNOF shows the clearest annular distribution around F. This is the statistical signature expected for the monkey-bar mechanism. Li remains associated with a nearby F while moving between neighboring metastable positions. Similar annular features are also present in $Li_4Nb_3O_9F$ and $Li_3Nb_2SiO_8F$, although their projected distributions are more complex. The two new compounds have higher Li concentrations around F and larger F-Li coordination numbers than LLNOF (Fig.S6). As a result, Li positions above or below F can overlap the projected F coordinate in a two-dimensional map. Therefore, intensity near the center should not be interpreted as Li occupying the F site. The full-cell PMF maps in Fig. S10 show how these local F-associated low-free-energy regions connect across each crystal. The combination of local ring-like distributions and longer-range connectivity supports an F-centered component of Li transport in all three frameworks.

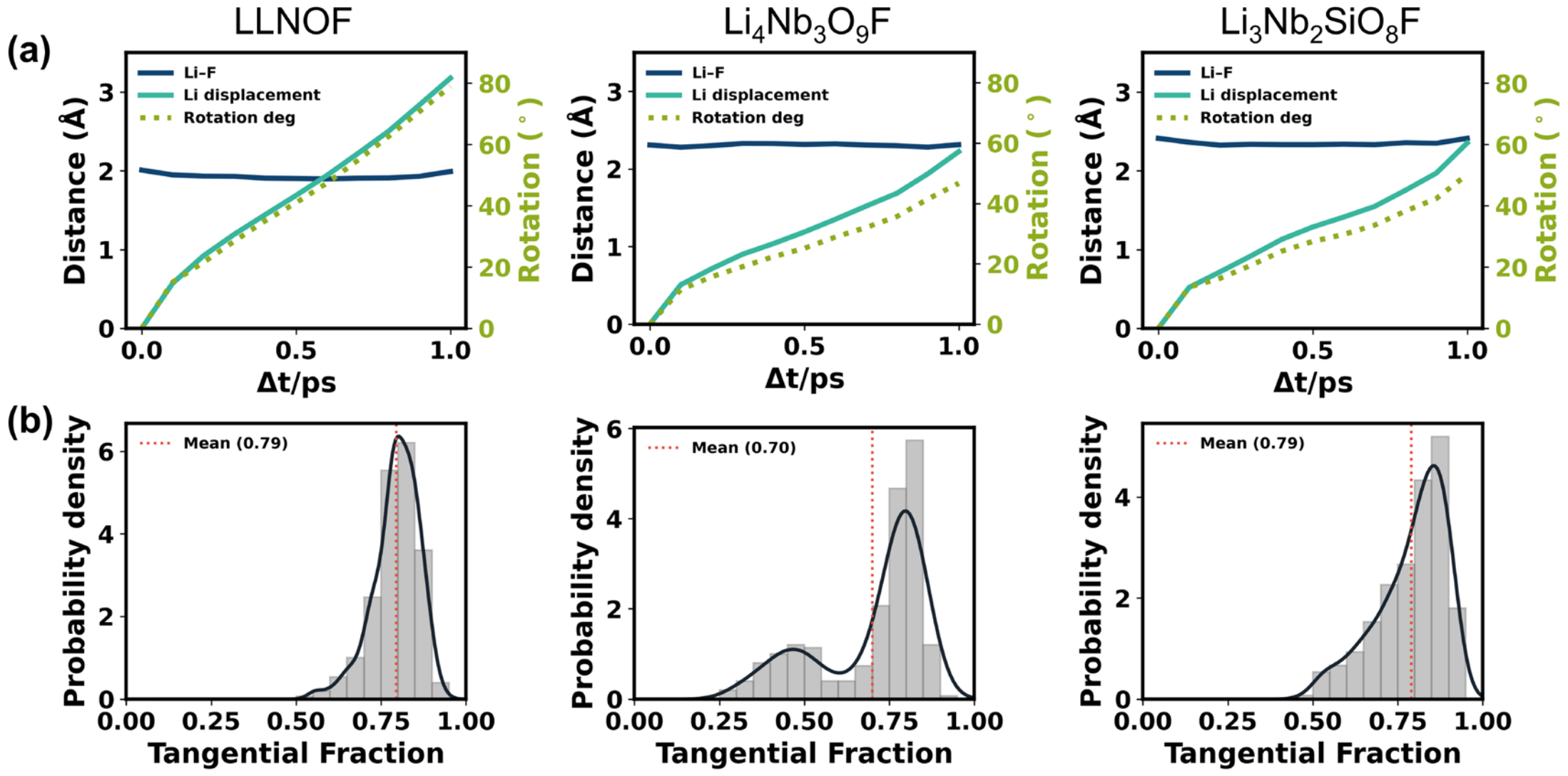

Fig. 7 (a) Mean distance of Li and pivot F, net Li displacement, and net rotation of the Li-F vector during 1 ps large migration events. (b) Probability distributions of the tangential fraction for LLNOF, $Li_4Nb_3O_9F$, and $Li_3Nb_2SiO_8F$.

To quantify the role of F during long-range migration, large displacement events were extracted from the 300 K, 3 ns trajectories. An event was defined as a Li displacement greater than 1.5 Å within a 1 ps window, and 300 events were retained for each material. For every event, the average distance between the migrating Li and each F atom was calculated over the 1 ps window. The F atom with the smallest time averaged Li-F distance was defined as the pivot F. Fig. 7 (a) compares the mean distance of Li and pivot F, the net Li displacement, and the net angular change of the Li-F vector. In all three materials, the distance of Li and pivot F changes only slightly while Li undergoes a clear net displacement and a large angular reorientation. The similar evolution of displacement and Li-F rotation supports that long range migration contains substantial migration around an F-centered pivot rather than simple radial separation from F. The Li migration was further decomposed into radial and tangential components relative to the pivot F (Fig. 7b). The average tangential fractions are approximately 0.79 for LLNOF, 0.70 for $Li_4Nb_3O_9F$, and 0.79 for $Li_3Nb_2SiO_8F$, showing that tangential motion contributes strongly to the selected large displacement events.

These favorable structures from distinct families show the shared features that F occupies Li-rich sites inside framework cavities or tunnels instead of replacing O in the Nb–O polyhedra. Around these F centers, Li migrates several nearby sites with a substantial angular component of motion. Long range diffusion is then possible when the open framework connects neighboring F-associated regions. LLNOF, $Li_4Nb_3O_9F$ and $Li_3Nb_2SiO_8F$ realize these conditions through different polyhedral topologies. The framework geometry controls the connectivity and anisotropy of transport, whereas the F-centered environment shapes the local Li coordination and migration pathways.

## 3. Conclusion

The design strategy in this work was derived from a structural feature of pyrochlore LLNOF, where a connected Nb–O framework encloses F-centered environments that can support Li motion between nearby metastable positions. We developed a topology guided strategy for designing oxyfluoride fast ion conductors from oxide frameworks. Large alkali metal oxide templates were used to preserve stable polyhedral networks while introducing F-centered Li environments into existing channels or cavities. MLIP screening, high temperature MD quenching, and DFT refinement were combined to reduce the large structural search space. O/F configurational sampling further showed that the low energy structures preferentially keep F in Li-rich channel environments instead of placing F in the Nb-O framework.

Using this workflow, we identified hexagonal tungsten bronze type $Li_4Nb_3O_9F$ and mixed octahedral-tetrahedral type $Li_3Nb_2SiO_8F$ as two new candidate conductors. Their DFT $E_{hull}$ values are 31.7 and 31.3 meV/atom, respectively, close to the 21.2 meV/atom value obtained for the experimentally accessible LLNOF reference. Direct 300 K simulations predict ionic conductivities of 13.46 mS/cm for $Li_4Nb_3O_9F$ and 1.66/mS cm for $Li_3Nb_2SiO_8F$, with activation energies of 0.19 and 0.24 eV from the high temperature Arrhenius plot.

These results support a simple design strategy in which the oxide framework provides structural stability and controls long range connectivity, whereas F-centered Li environments create locally accessible metastable positions for fast Li migration. This separation of roles allows the transport mechanism observed in pyrochlore LLNOF to be transferred to other framework families. The results therefore expand the structural space of oxyfluoride solid electrolytes and provide a practical route for searching beyond known pyrochlores.

## 4. Methods

All DFT calculations were performed with the Vienna Ab initio Simulation Package (VASP[28]) using a plane-wave basis and the Perdew-Burke-Ernzerhof (PBE[29]) exchange-correlation functional. A plane-wave cutoff energy of 520 eV was used throughout. Brillouin-zone sampling was selected with a k-point spacing not exceeding 0.05 $Å^{-1}$ to maintain comparable reciprocal space resolution for cells of different sizes. The electronic energy convergence criterion was $1 \times 10^{-5}$ eV, and structural relaxation was continued until the maximum force was below 0.01 eV $Å^{-1}$.

The NequIP-OAM-L potential[15,16] was fine-tuned using 2160 DFT-labeled structures from the three oxyfluoride systems, including 1800 fixed-cell NVT frames and 360 variable-cell NPT frames. The dataset was divided into training, validation, and test sets in an 8:1:1 ratio. Fine-tuning used the AdamW optimizer with an initial learning rate of $2 \times 10^{-4}$ and a weight decay of $1 \times 10^{-8}$. The loss function combined the errors in energy per atom, atomic forces, and stress: $\mathcal{L} = w_E \cdot \mathcal{L}_{\text{energy/atom}} + w_F \cdot \mathcal{L}_{\text{forces}} + w_S \cdot \mathcal{L}_{\text{stress}}$, with $w_E = w_F = w_S = 1.0$. Model performance was evaluated using RMSEs for energy, force, and stress. An additional independent set of 900 configurations (300 NVT and 600 NPT) were used to evaluate transferability after fine-tuning.

All MD simulations were carried out with LAMMPS[30] using either the pretrained or fine-tuned NequIP model. A time step of 1 fs was used. Temperature was controlled with a Nose-Hoover thermostat[31] with a damping time of 0.1 ps during simulations. All the simulations by fine-tuned NequIP model were first performed in the NPT ensemble to relax the lattice at the target temperature before NVT runs. At each temperature, three independent trajectories with different randomly initialized velocities were generated. The Li MSD was averaged over the three replicas. Diffusion coefficients were obtained from linear fits to the MSD, using the central 20-80% portion of each trajectory.

The radial potential of mean force was obtained from the Li-F radial distribution function $g(r)$ using $W(r) = -k_B T \cdot lng(r)$, where $k_B$ is the Boltzmann constant and $T$ is the simulation temperature. The corresponding radial free energy barrier was defined as $\Delta G = W(r_{max}) - W(r_{min})$, where $r_{min}$ and $r_{max}$ denote the neighboring minimum and maximum that define the relevant coordination shell barrier. This value describes the local free-energy cost of changing the Li–F separation. To visualize the local Li migration environment, F-centered free energy maps were constructed from the 300 K trajectories. Each F atom was treated as a local origin, and the relative positions of nearby Li ions were accumulated and projected onto the Cartesian xy, xz, and yz planes. The projected probability density P was converted to a relative PMF using $\Delta G = -k_B T \cdot ln(P/P_{max})$, where $P_{max}$ is the maximum probability density in the corresponding map[2]. All maps were displayed over a free-energy range of 0–0.20 eV to allow consistent comparison among the three materials.

Large displacement events were identified from the 300 K, 3 ns trajectories using a threshold of 1.5 Å net Li displacement within a 1 ps window. Up to 300 events were retained for each structure. For each event, the F atom with the smallest time averaged distance to the migrating Li was defined as the pivot F. Tangential and radial Li motion relative to this pivot was then analyzed. At time $t$, the F-to-Li vector is $\vec{r}_0 = \vec{r}_{Li}(t) - \vec{r}_F(t)$ , and at $t + \Delta t$ it is $\vec{r}_1 = \vec{r}_{Li}(t + \Delta t) - \vec{r}_F(t + \Delta t)$ With $r_0 = |\vec{r}_0|$, $r_1 = |\vec{r}_1|$ and $\theta = arccos\left(\frac{\vec{r}_0 \cdot \vec{r}_1}{r_0 \cdot r_1}\right)$, the tangential displacement was approximated as $s_{tan} = \frac{r_0 + r_1}{2} \cdot \theta$ and the radial displacement as $s_{rad} = |r_1 - r_0|$. The tangential fraction was defined as $f_{tan} = \frac{s_{tan}}{s_{tan} + s_{rad}}$, where larger values indicate migration dominated by rotation around F. Trajectories were saved every 10 fs. A $\Delta t$ of 20 fs was used for the local decomposition, giving 51 sampled points across each 1 ps event window.

## 5. Acknowledgements

This work was supported by funding from the Strategic Priority Research Program of Chinese Academy of Sciences (grant no. XDB1040302), and Beijing Natrual Science Foundation (Z250005). The governance of data was performed on the MatElab platform, developed by the Condensed Matter Physics Data Center of Chinese Academy of Sciences. We thank the computing resources provided by the National Supercomputer Center in Tianjin.

## References

1. Famprikis, T., Canepa, P., Dawson, J. A., Islam, M. S. & Masquelier, C. Fundamentals of inorganic solid-state electrolytes for batteries. *Nat. Mater.* **18**, 1278–1291 (2019).

2. Wang, Y. *et al.* Design principles for solid-state lithium superionic conductors.

*Nature Mater* **14**, 1026–1031 (2015).

3. Jun, K. *et al.* Lithium superionic conductors with corner-sharing frameworks. *Nat. Mater.* **21**, 924–931 (2022).

4. Kageyama, H. *et al.* Expanding frontiers in materials chemistry and physics with multiple anions. *Nat Commun* **9**, 772 (2018).

5. Kraft, M. A. *et al.* Influence of Lattice Polarizability on the Ionic Conductivity in the Lithium Superionic Argyrodites $Li_6PS_5X$ (X = Cl, Br, I). *J. Am. Chem. Soc.* **139**, 10909–10918 (2017).

6. Morgan, B. J. Mechanistic Origin of Superionic Lithium Diffusion in Anion-Disordered $Li_6PS_5X$ Argyrodites. *Chem. Mater.* **33**, 2004–2018 (2021).

7. Di Stefano, D. *et al.* Superionic Diffusion through Frustrated Energy Landscape. *Chem* **5**, 2450–2460 (2019).

8. Yang, Q. *et al.* New fast ion conductors discovered through the structural characteristic involving isolated anions. *npj Comput Mater* **11**, 67 (2025).

9. Tanaka, Y. *et al.* New Oxyhalide Solid Electrolytes with High Lithium Ionic Conductivity >10 mS $cm^{-1}$ for All-Solid-State Batteries. *Angew Chem Int Ed* **62**, e202217581 (2023).

10. Singh, B. *et al.* Critical Role of Framework Flexibility and Disorder in Driving High Ionic Conductivity in $LiNbOCl_4$. *J. Am. Chem. Soc.* **146**, 17158–17169 (2024).

11. Aimi, A., Onodera, H., Shimonishi, Y., Fujimoto, K. & Yoshida, S. High Li-Ion Conductivity in Pyrochlore-Type Solid Electrolyte $Li_{2-x}La_{(1+x)/3}M_2O_6F$ (M = Nb, Ta). *Chem. Mater.* **36**, 3717–3725 (2024).

12. Kuwata, N. *et al.* Fast lithium-ion diffusion in pyrochlore-type oxyfluoride Li1.25La0.58Nb2O6F. *Solid State Ionics* **428**, 116924 (2025).

13. Fujita, Y., Takeuchi, T., Ito, Y. & Okumura, T. Synthesis of Pyrochlore-type $Li_{1.25}$ $La_{0.58}$ $Nb_2$ $O_6$ F Solid Electrolyte via Spark Plasma Sintering. *ACS Materials Lett.* **8**, 1080–1084 (2026).

14. Yajima, T., Takazawa, C., Sato, T. & Iriyama, Y. Migration-Coupled LocalFluoride Relaxation in Li2– *x* La(1+ *x* )/3Nb2O6F SingleCrystals. *Journal of the American Chemical Society* **148**, 36863–36869 (2026).

15. Tan, C. W. *et al.* High-performance training and inference for deep equivariant interatomic potentials. *Digital Discovery* **5**, 1558–1567 (2026).

16. Batzner, S. *et al.* E(3)-equivariant graph neural networks for data-efficient and accurate interatomic potentials. *Nat. Commun.* **13**, 2453 (2022).

17. Sun, W. *et al.* The thermodynamic scale of inorganic crystalline metastability. *Sci. Adv.* **2**, e1600225 (2016).

18. Zhu, Z., Chu, I.-H. & Ong, S. P. Li3Y(PS4)2 and Li5PS4Cl2: New Lithium Superionic Conductors Predicted from Silver Thiophosphates using Efficiently Tiered Ab Initio Molecular Dynamics Simulations. *Chem. Mater.* **29**, 2474–2484 (2017).

19. Jain, A. *et al.* Commentary: The Materials Project: A materials genome approach to accelerating materials innovation. *APL materials* **1**, (2013).

20. Pan, H. *et al.* Benchmarking Coordination Number Prediction Algorithms on Inorganic Crystal Structures. *Inorg. Chem.* **60**, 1590–1603 (2021).

21. Ong, S. P. *et al.* Python Materials Genomics (pymatgen): A robust, open-source python library for materials analysis. *Computational Materials Science* **68**, 314–319 (2013).

22. Aykol, M., Dwaraknath, S. S., Sun, W. & Persson, K. A. Thermodynamic limit for synthesis of metastable inorganic materials. *Sci. Adv.* **4**, eaaq0148 (2018).

23. Määttänen, S. & Karttunen, A. J. Structure prediction of mixed-anion perovskites: systematic approach integrating octahedral tilting and anion ordering. *Dalton Trans.* **54**, 11315–11323 (2025).

24. Xu, X. & Jiang, H. Anion order in perovskite oxynitrides $AMO_2N$ (A = Ba, Sr, Ca; M = Ta, Nb): a first-principles based investigation. *RSC Adv.* **10**, 24410–24418 (2020).

25. Jalem, R., Takada, K., Onodera, H. & Yoshida, S. Crystal structure, stability and Li superionic conductivity of pyrochlore-type solid electrolyte $Li_{2-x}La_{(1+x)/3}Nb_2O_6F$: a first-principles calculation study. *J. Mater. Chem. A* **12**, 33099–33113 (2024).

26. Kuwata, N. *et al.* Fast lithium-ion diffusion in pyrochlore-type oxyfluoride Li1.25La0.58Nb2O6F. *Solid State Ionics* **428**, 116924 (2025).

27. Qi, J. *et al.* Bridging the gap between simulated and experimental ionic conductivities in lithium superionic conductors. *Materials Today Physics* **21**, 100463 (2021).

28. Kresse, G. & Furthmüller, J. Efficiency of ab-initio total energy calculations for metals and semiconductors using a plane-wave basis set. *Computational materials science* **6**, 15–50 (1996).

29. Perdew, J. P., Ernzerhof, M. & Burke, K. Rationale for mixing exact exchange with density functional approximations. *The Journal of chemical physics* **105**, 9982–9985 (1996).

30. Thompson, A. P. *et al.* LAMMPS - a flexible simulation tool for particle-based materials modeling at the atomic, meso, and continuum scales. *Computer Physics Communications* **271**, 108171 (2022).

31. Evans, D. J. & Holian, B. L. The nose-hoover thermostat. *Journal of Chemical Physics* **83**, 4069–4074 (1985).

Table S1. Oxide templates with frameworks similar to pyrochlore structures from the Materials Project.

| Materials Project ID | Formula | Space group | Energy above hull (eV/atom) | Theoretical |
| --- | --- | --- | --- | --- |
| mp-1539190 | Cs2Hf(WO4)3 | R-3m | 0 | TRUE |
| mp-2747986 | CsU2O6 | Imma | 0 | TRUE |
| mp-1540169 | CsSbWO6 | Imma | 0 | TRUE |
| | | ...... | | |
| mp-3204404 | Cs2Sn(TeO4)3 | R-3m | 0 | TRUE |
| mp-3205257 | Cs2Zr(TeO4)3 | R-3m | 0 | TRUE |
| mp-3301855 | RbPaTeO6 | Imma | 0 | TRUE |

Table S2. Oxide templates with hexagonal tungsten bronze (HTB) type frameworks from the Materials Project.

| Materials Project ID | Formula | Space group | Energy above hull (eV/atom) | Theoretical |
| --- | --- | --- | --- | --- |
| mp-706249 | Rb(WO3)4 | P6/mmm | 0.00153 | TRUE |
| mp-3212367 | Cs2Te(WO4)3 | P6_3mc | 0 | TRUE |
| mp-562767 | Cs2Te(MoO4)3 | P6_3 | 0.012548 | FALSE |
| | | ...... | | |
| mp-757546 | K3Ta8O21 | P6_3/mcm | 0 | TRUE |
| mp-3278566 | K(OsO3)6 | P6/mmm | 0 | TRUE |
| mp-3279903 | Rb(OsO3)3 | P6/mmm | 0 | TRUE |

Table S3. Oxide templates with mixed octahedral and tetrahedral (Mixed O-T) type frameworks from the Materials Project.

| Materials Project ID | Formula | Space group | Energy above hull (eV/atom) | Theoretical |
| --- | --- | --- | --- | --- |
| mp-1203289 | CsGeSbO5 | I4_122 | 0 | FALSE |
| mp-579214 | Rb3Mo4(P2O11)2 | C222_1 | 0.001359 | TRUE |
| mp-1226234 | CsTi3P5O19 | Cc | 0.006868 | TRUE |
| | | ...... | | |
| mp-3302877 | RbTa2PO8 | R3 | 0 | TRUE |
| mp-3204394 | K4Ca(GeO3)3 | C2 | 0 | TRUE |
| mp-3293665 | K4Ca(SiO3)3 | Ama2 | 0 | TRUE |

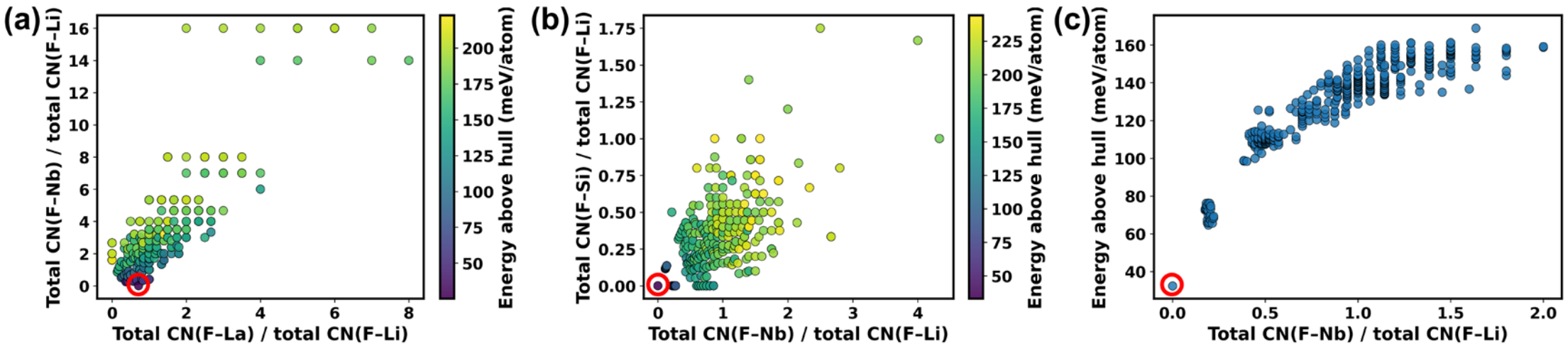

Fig. S1. Relation between F local coordination and configuration energy for (a) LLNOF, (b) $Li_3Nb_2SiO_8F$, and (c) $Li_4Nb_3O_9F$. Red circles mark the configurations selected by the structure generation workflow.

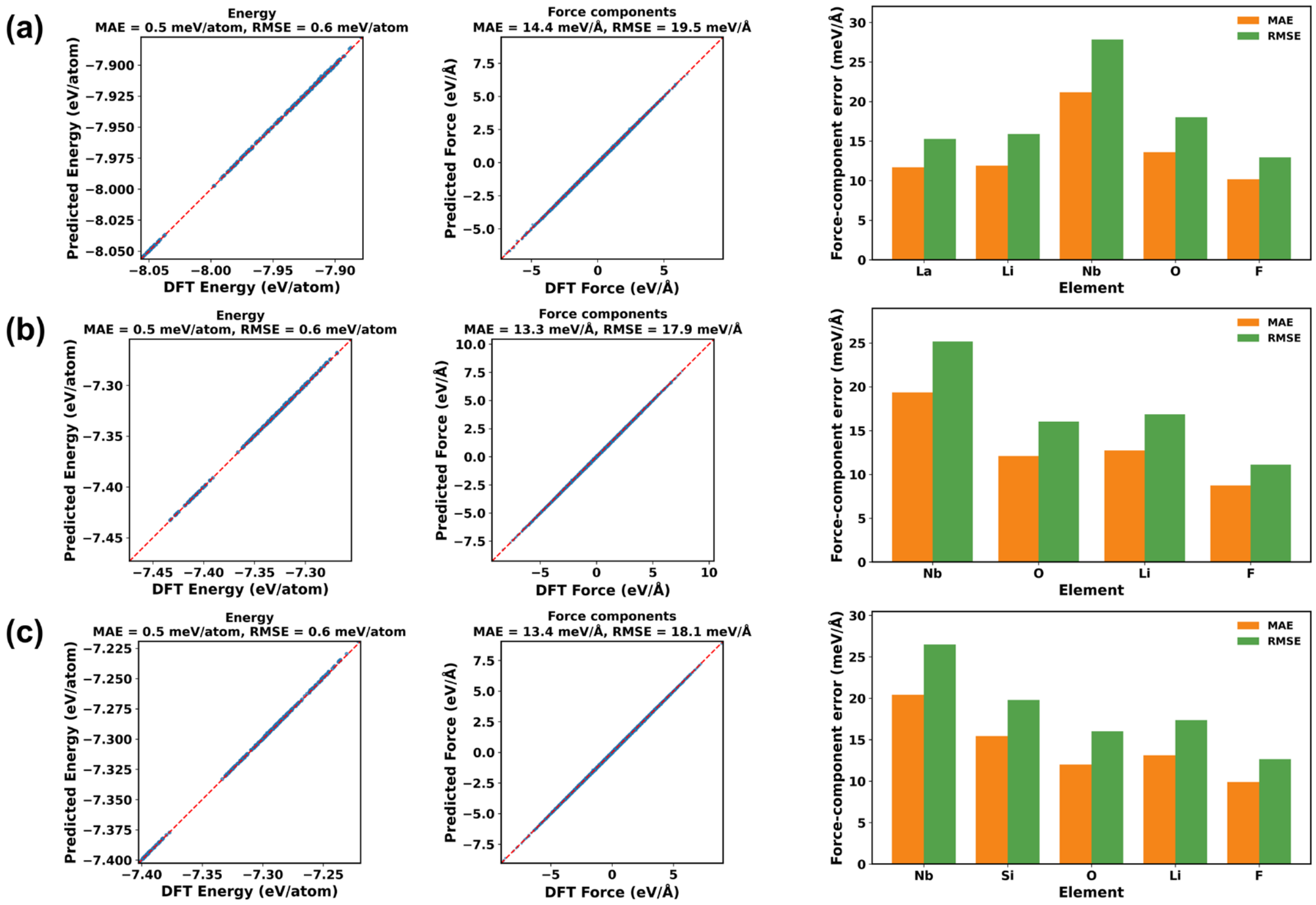

Fig. S2. Performance of models fine-tuned and tested on data from the same structure: (a) LLNOF, (b) $Li_4Nb_3O_9F$, and (c) $Li_3Nb_2SiO_8F$.

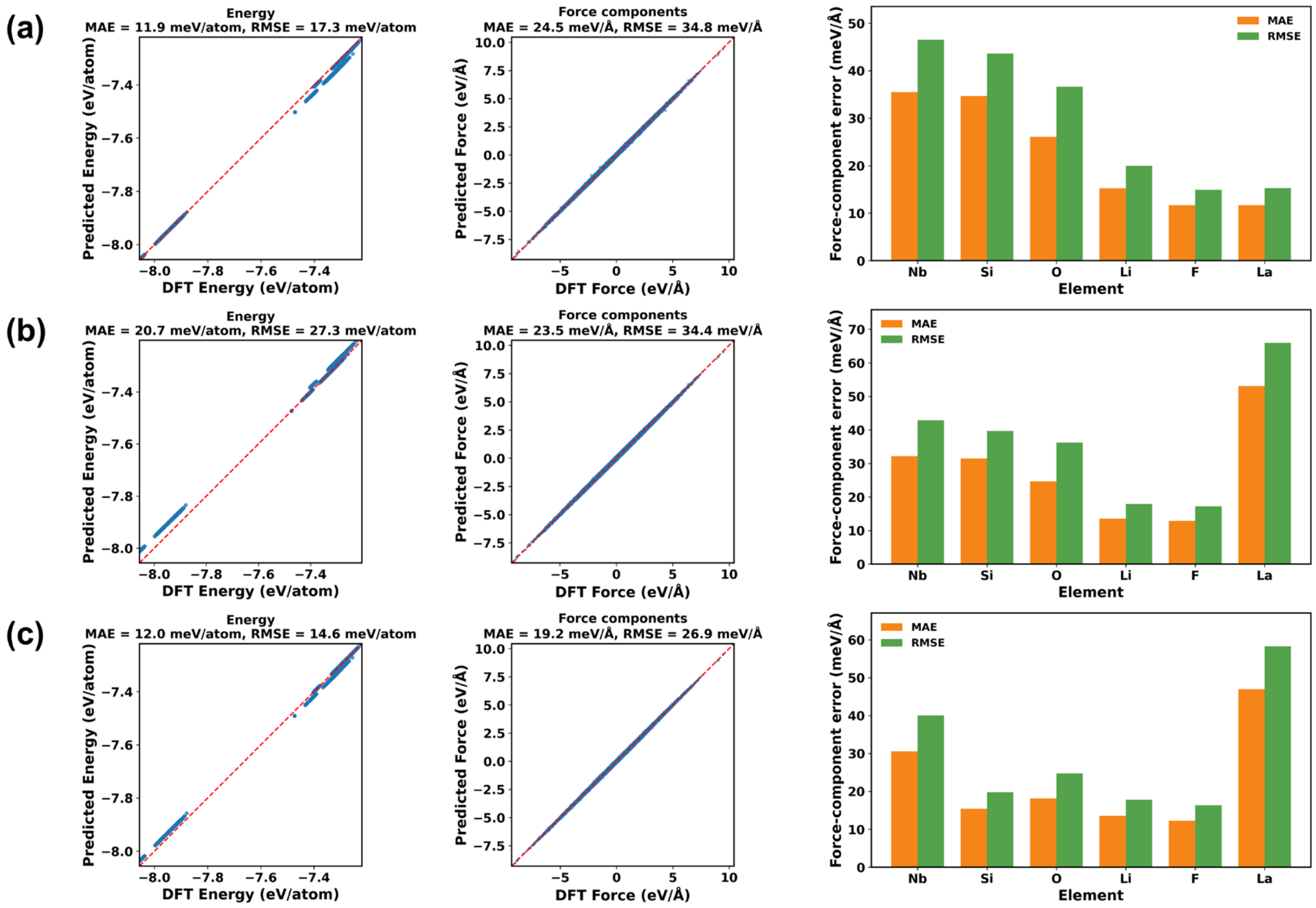

Fig. S3. Performance on the combined test set of models fine-tuned only on (a) LLNOF, (b) $Li_4Nb_3O_9F$, or (c) $Li_3Nb_2SiO_8F$.

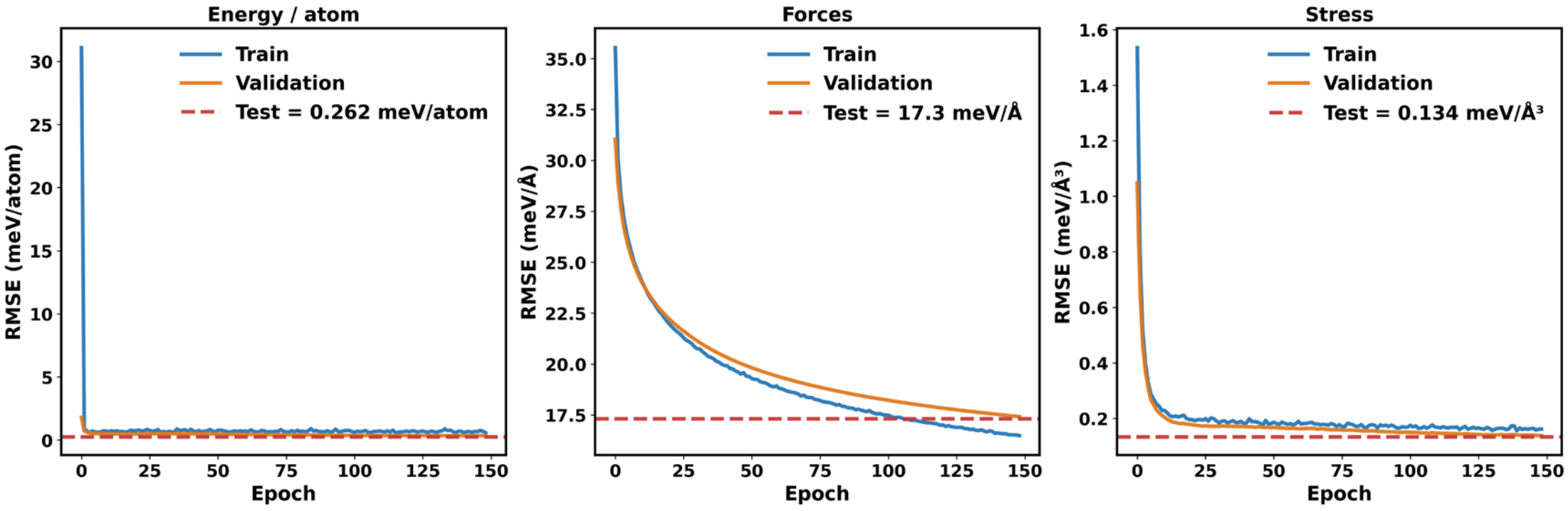

Fig. S4. Root mean square errors (RMSEs) for energy, force, and stress in training validating and testing of the fine-tuned model.

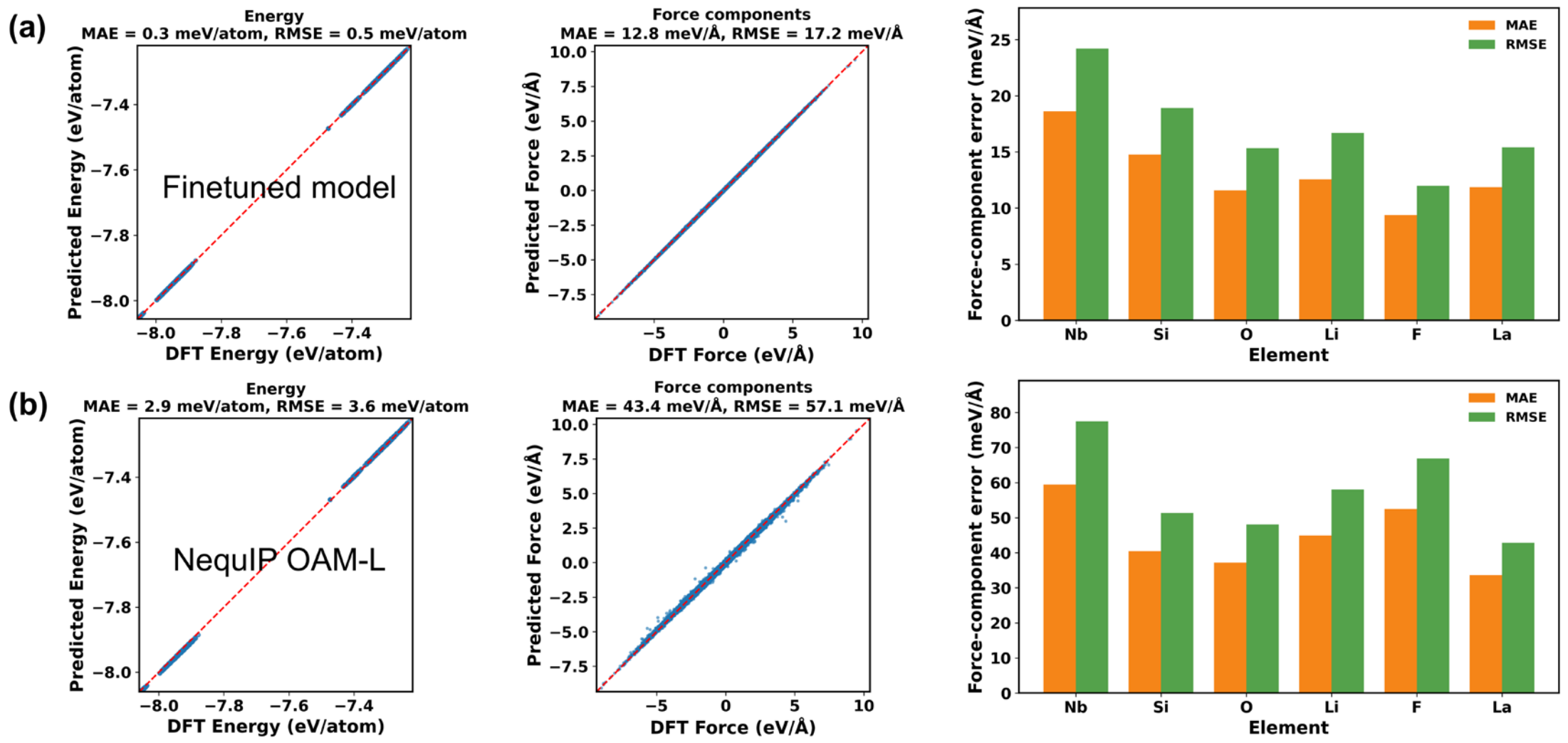

Fig. S5. Performance on the independent 900 frame test set. Energy and force predictions and element resolved force errors are shown for the (a)(b) fine-tuned model and (c)(d) pretrained NequIP-OAM-L model.

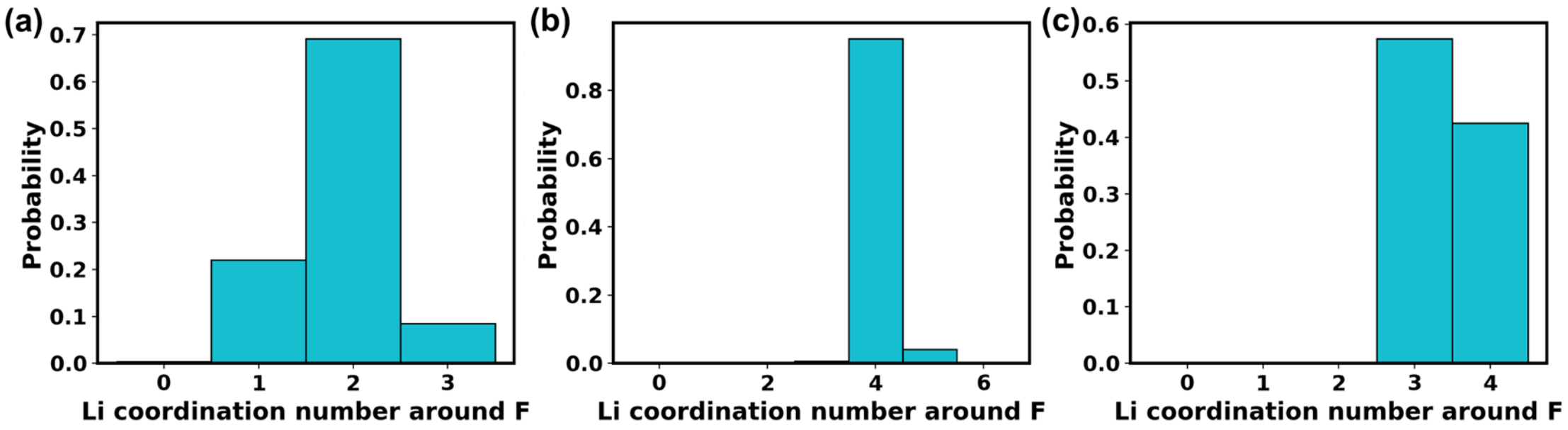

Fig. S6. Distribution of the number of Li neighbors around F during the 3 ns simulations of (a) LLNOF, (b) $Li_4Nb_3O_9F$, and (c) $Li_3Nb_2SiO_8F$.

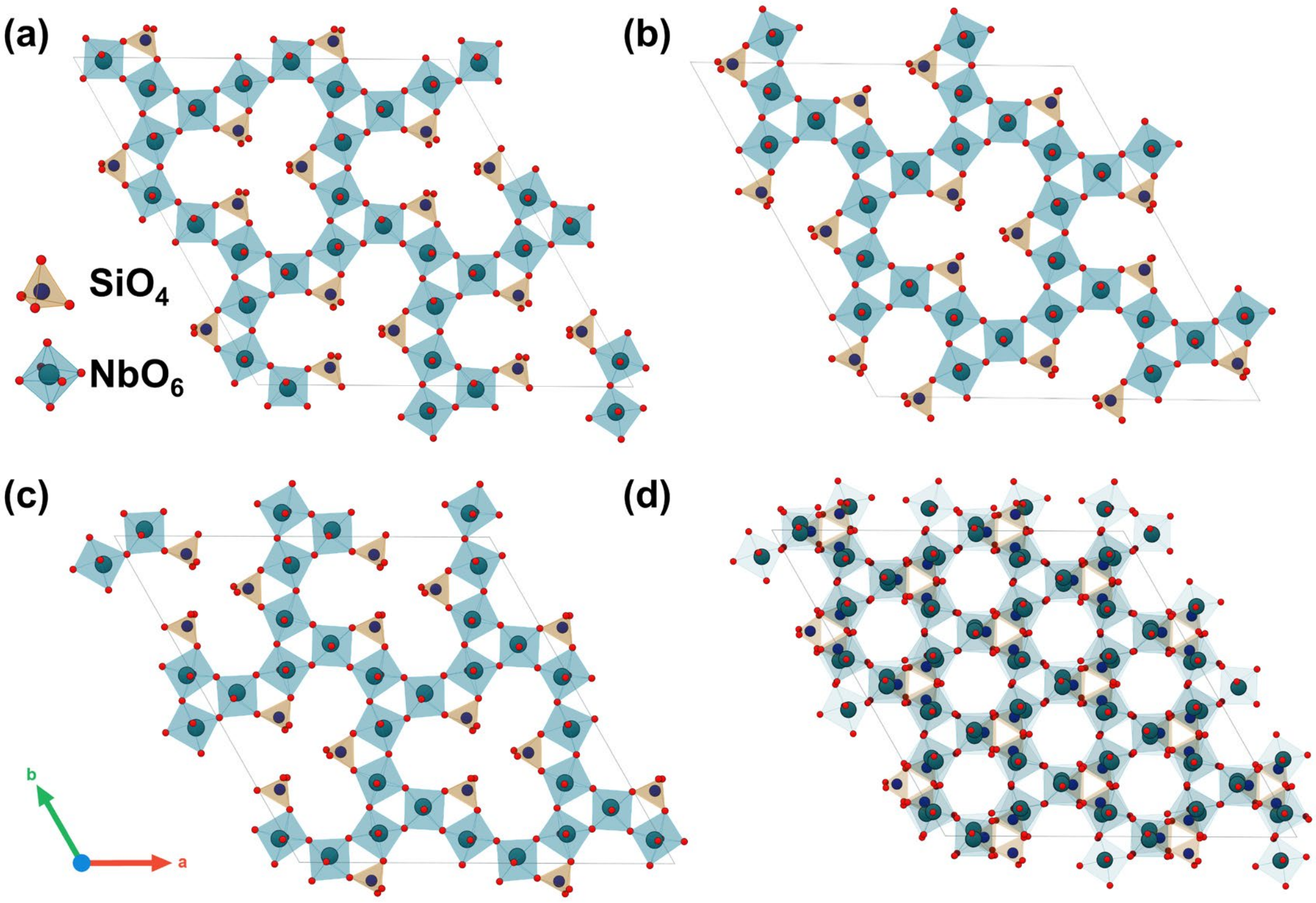

Fig. S7. Layer structure of $Li_3Nb_2SiO_8F$. (a) Top, (b) middle, and (c) bottom $NbO_6$–$SiO_4$ layers. (d) Complete framework formed by the three shifted layers.

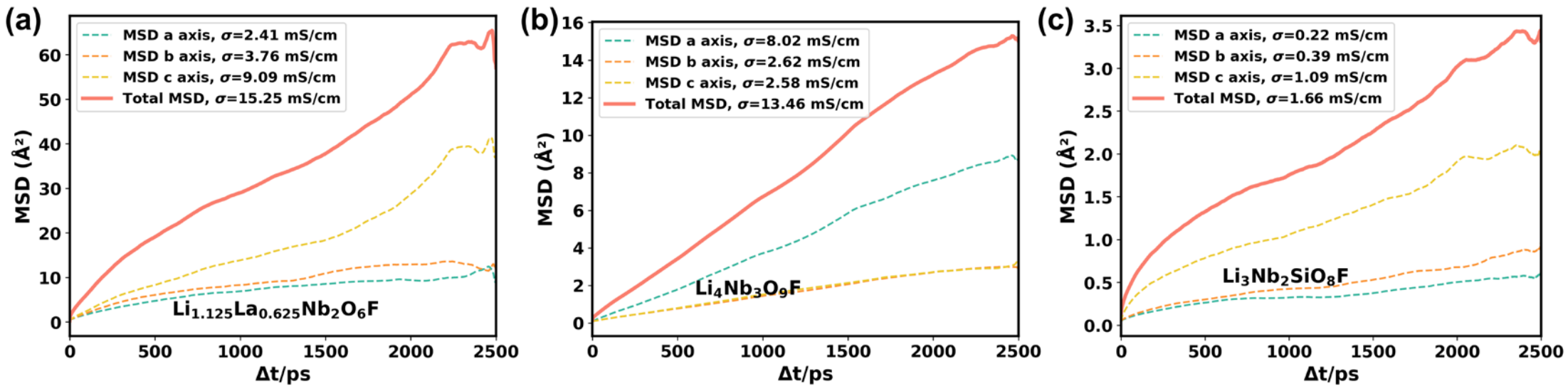

Fig. S8. Direction resolved Li MSD at 300 K from 3 ns simulations with the fine-tuned model for (a) LLNOF, (b) $Li_4Nb_3O_9F$, and (c) $Li_3Nb_2SiO_8F$.

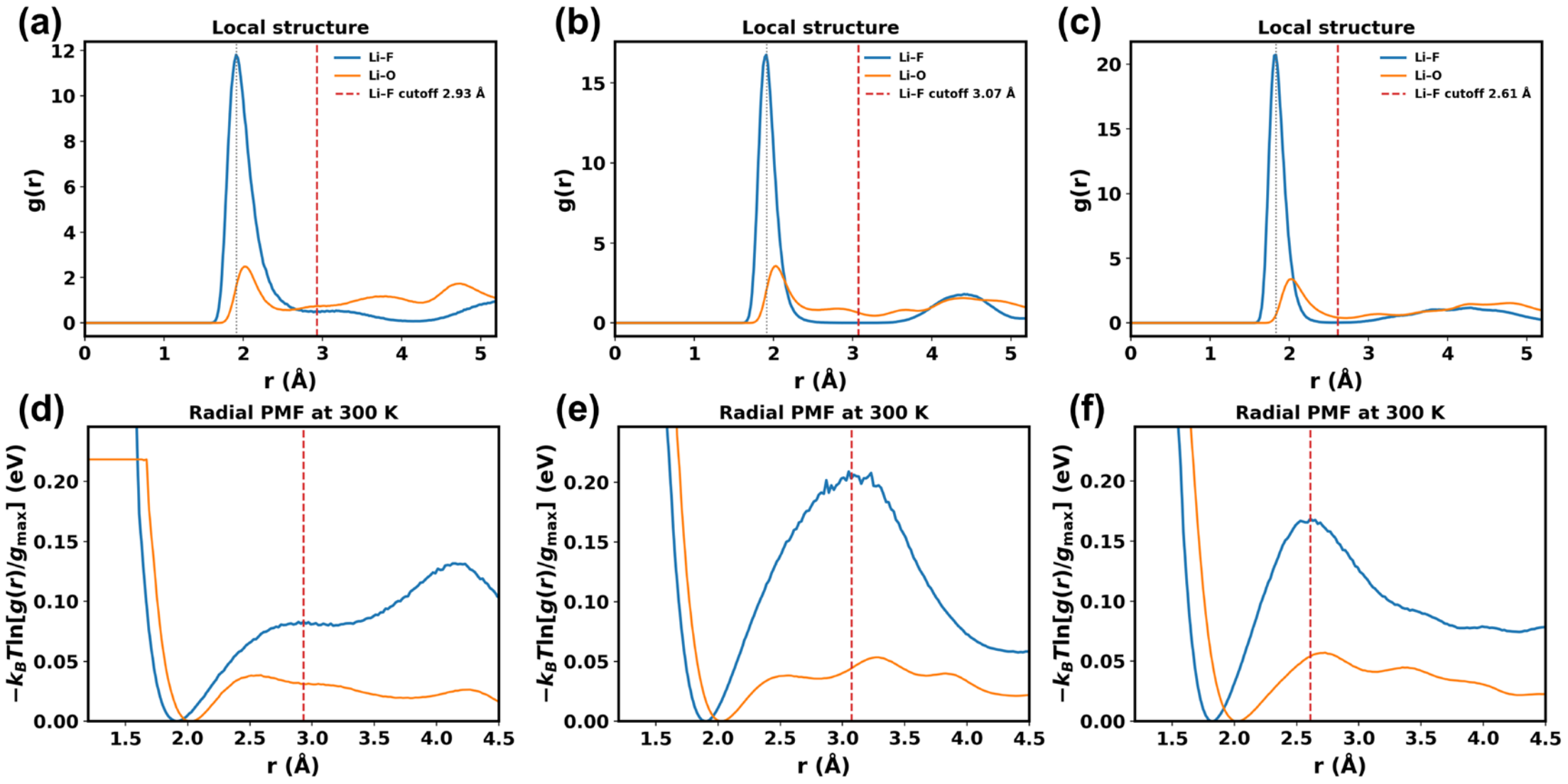

Fig. S9. Local radial structure and free energy at 300 K. Li–F and Li–O radial distribution functions for (a) LLNOF, (b) $Li_4Nb_3O_9F$, and (c) $Li_3Nb_2SiO_8F$. Corresponding radial PMFs for (d) LLNOF, (e) $Li_4Nb_3O_9F$, and (f) $Li_3Nb_2SiO_8F$. Dotted lines mark the first Li–F neighbor cutoffs of 2.93, 3.07, and 2.61 Å.

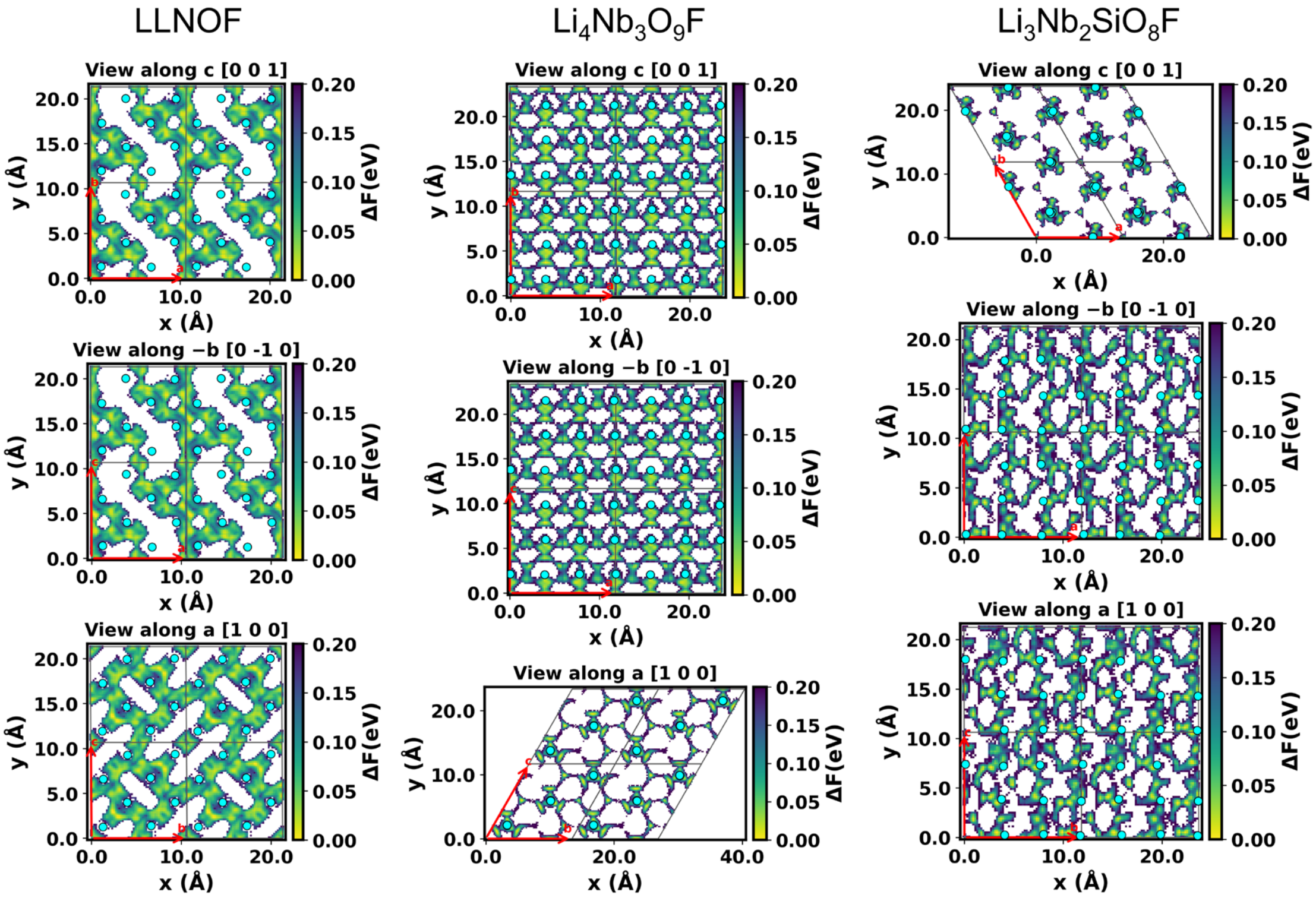

Fig. S10. Full-cell Li potential of mean force (PMF) maps obtained from the 300 K MD trajectories for LLNOF (left), $Li_4Nb_3O_9F$ (middle), and $Li_3Nb_2SiO_8F$ (right). Cyan circles mark the positions of individual F sites. The displayed regions correspond to relative PMFs below 0.2 eV

and illustrate the connectivity of Li-accessible pathways.